\documentclass{article}

\usepackage{arxiv}

\usepackage[utf8]{inputenc} 
\usepackage[T1]{fontenc}    
\usepackage{lmodern}        
\usepackage{hyperref}       
\usepackage{url}            
\usepackage{booktabs}       
\usepackage{amsfonts}       
\usepackage{nicefrac}       
\usepackage{microtype}      
\usepackage{graphicx}

\title{Discerning Changes in the Global Geography of Cybercrime}

\author{
    Jonathan Lusthaus
   \\
    Department of Sociology, Oxford School of Global and Area Studies \\
    University of Oxford \\
  Oxford, UK \\
  \texttt{\href{mailto:jonathan.lusthuas@sociology.ox.ac.uk}{\nolinkurl{jonathan.lusthuas@sociology.ox.ac.uk}}} \\
   \And
    Miranda Bruce
   \\
    Independent Researcher \\
  Australia \\
  \texttt{} \\
   \And
    Ridhi Kashyap
   \\
    Department of Sociology, Leverhulme Centre for Demographic
Science \\
    University of Oxford \\
  Oxford, UK \\
  \texttt{} \\
   \And
    Federico Varese
   \\
    Centre d'études européennes et de politique comparée \\
    Sciences Po \\
  Paris, France \\
  \texttt{} \\
  }

\NewDocumentCommand\citeproctext{}{}

\makeatletter
 \let\@cite@ofmt\@firstofone
 \def\@biblabel#1{}
 \def\@cite#1#2{{#1\if@tempswa , #2\fi}}
\makeatother
\newlength{\cslhangindent}
\newlength{\csllabelwidth}
\newenvironment{CSLReferences}[2] 
 {\begin{list}{}{%
  \setlength{\itemindent}{0pt}
  \setlength{\leftmargin}{0pt}
  \setlength{\parsep}{0pt}
  \ifodd #1
   \setlength{\leftmargin}{\cslhangindent}
   \setlength{\itemindent}{-1\cslhangindent}
  \fi
  \setlength{\itemsep}{#2\baselineskip}}}
 {\end{list}}
\usepackage{calc}

\AtBeginEnvironment{quote}{\small\setlength{\leftmargin}{1.5cm}\setlength{\rightmargin}{1.5cm}}
\usepackage{booktabs}
\usepackage{longtable}
\usepackage{array}
\usepackage{multirow}
\usepackage{wrapfig}
\usepackage{float}
\usepackage{colortbl}
\usepackage{pdflscape}
\usepackage{tabularx}
\usepackage{xltabular}
\usepackage{threeparttable}
\usepackage{threeparttablex}
\usepackage[normalem]{ulem}
\usepackage{makecell}
\usepackage{xcolor}
\begin{document}
\maketitle

\begin{abstract}
This paper presents results from the second wave of the World Cybercrime
Index (WCI), conducted in 2023, and compares them with the first wave of
results from 2021. Our analysis reveals some key findings. First, a
relatively small number of countries hold high rankings across both
years, and the identity of these countries is largely the same. Second,
despite a small collection of countries receiving significantly higher
scores, more than 90 countries were nominated as significant cybercrime
hubs across both years. Third, there is evidence that recent
geographically-specific cybercrime trends -- including the rise of scams
in China and India, and the ripple effects of the Russian invasion of
Ukraine -- are reflected in WCI 2023. In summary, the results across the
two survey waves are consistent, with some relatively limited rather
than widespread changes discerned. While questions of validity are more
complex, this consistency in results suggests that the WCI measurement
is reliable. It also suggests a hypothesis -- subject to testing with
additional data/methods -- that the global geography of cybercrime does
not change rapidly.
\end{abstract}


\section{Introduction and background}\label{introduction-and-background}

In recent years, there has been a rising interest in the geography of
cybercrime. Despite the growth in research output, several scholars have
noted the challenges around measuring cybercriminality at country level
(Chen et al. 2023; Hall et al. 2021; Hall and Yarwood 2024; Kigerl 2012;
Lusthaus et al. 2020; Lusthaus and Varese 2021; McCombie et al. 2009).
Cybercriminals are a hidden population, and no sampling frame exists for
this population. As such, much of the existing work on this topic, both
within academia and industry, has relied on technical datasets that
better capture the geography of cyberattacks, rather than the location
of cybercriminal offenders around the world. Attempting to solve this
measurement puzzle through digital data alone risks significant bias, as
this form of data ``captures artefacts of the digital infrastructure or
proxy (obfuscation) services used by cybercriminals, rather than their
true physical location'' (Bruce et al. 2024). As Kigerl (2012) puts it:
``Where the cybercriminals live is not necessarily where the
cyberattacks are coming from. An offender from Romania can control
zombies in a botnet, mostly located in the United States, from which to
send spam to countries all over the world, with links contained in them
to phishing sites located in China. The cybercriminal's reach is not
limited by national borders'' (p.~473).

There is no easy fix to this challenge. It's possible a technical
solution to this puzzle may emerge, so various forms of telemetry could
be used to establish offender geography rather than attack geography.
But this has yet to happen. Another avenue would be to gather legal
records from jurisdictions from across the globe. The advantage of this
is that these data contain highly specific forms of offender
attribution. But there is a clear disadvantage and another challenge for
measurement: rather than being the geography of cybercrime offenders at
scale, these records are much more likely to measure law enforcement
interest in cybercrime in a given country, and the investigation
priorities of their agencies. The investigations would also not capture
the kinds of offenders who successfully evade prosecution; data coverage
is likely to be both patchy and skewed (for a discussion, see (Holt
2018; Lee et al. 2019)). In sum, some of the most obvious approaches to
this measurement challenge suffer from one of two flaws, which are
pulling in opposite directions. On the one hand, data needs to
accurately attribute the true location of offenders (which technical
data often does not). On the other hand, this needs to be done at scale
and in a valid and reliable way (which legal data often does not).

The World Cybercrime Index (WCI) attempted to address this challenging
measurement problem. Through an expert survey carried out in 2021, with
participants drawn from a pool of leading public and private sector
cybercrime investigators and intelligence professionals from around the
globe. Through this approach, the WCI provides a metric that avoids some
of the validity concerns associated with technical data. While the WCI
faces its own measurement challenges (discussed in (Bruce et al. 2024)
and in further detail below in the limitations section), it balances the
competing needs for meaningful attribution and scale. Its success relies
on two interrelated elements. First, the key to attribution is an elite
and closely vetted sample of cybercrime experts who have direct
knowledge of cybercriminals and their operations. As these investigators
and intelligence professionals are not limited only to prosecuted cases,
they can make broader assessments about global cybercrime geography.
Second, the survey instrument needs to be well designed and refined to
measure cybercrime geography in a valid and reliable way. These elements
are discussed in further detail in the methods section.

The WCI was deployed a second time in 2023 (and with plans for future
waves further apart). The reason for taking multiple measures over time
is to update the results and allow for an assessment of how the global
geography of cybercrime might change over time. This connects with a
broader debate about how much cybercrime should be conceived as a
dynamic fast-moving phenomenon, balanced against views that cybercrime
is somewhat entrenched, conventional, and slower moving than many
realise (for an overview see (Lee et al. 2019)). This connects with
broader discussions of how much the organisation of cybercrime is
virtual or embedded within offline social networks and settings
(Lusthaus and Varese 2021; Lusthaus 2024, 2018; Leukfeldt et al. 2017;
Leukfeldt 2014). The WCI can contribute to this debate by capturing any
global shifts in offender location and activity over time.

As a first step to identifying any shifts in cybercrime geography, this
paper directly compares the results from the two waves of the WCI (2021
and 2023) to examine what may have changed, whether there are emerging
trends and what elements remained the same. Given there are only two
waves of data -- two years apart -- this longitudinal line of research
should be viewed as preliminary and suggestive. But by combining and
comparing the two waves of WCI data, we are also able to use this paper
to engage more deeply with both the methods of this index and its
results, beyond what the initial publication of the WCI allowed (Bruce
et al. 2024). The next section briefly examines the data and methods
that underpin the WCI across both waves. The following two sections
respectively outline and then discuss the key findings.

\section{Data and methods}\label{data-and-methods}

As noted, given the weaknesses around other forms of data, the WCI
centres on an expert survey. Such data can be ``extrapolated and
operationalised'', and attribution -- a key weakness of technical data
-- can be an important part of the survey design, ``as long as the
participants in the sample have an extensive knowledge of cybercriminals
and their operations'' (Lusthaus et al. 2020). The second wave of the
survey was deployed between April and December of 2023. For ease of
reference, the below subsections outline the methods of the 2021 survey,
which were retained for the 2023 wave (further details can be found in
(Bruce et al. 2024)). The final two subsections are specific to the
survey design and participant pool in 2023.

\subsection{Survey design}\label{survey-design}

The development of the survey instrument had three phases. First, focus
groups were carried out with cybercrime intelligence/investigations.
These focus groups proved important for developing the survey
instrument, particularly in refining the key categories of cybercrime we
used, and in ensuring the survey would be easily understood by
participants. Some key terms mentioned in the survey, such as
``professionalism'' and ``impact'', were a product of these focus
groups. Second, we tested the survey instrument with a pilot, utilising
some representatives from the focus groups alongside additional
participants. This provided a technical test, as well as a final
opportunity for minor refinements. The survey was then deployed.

As outlined in its introduction, the survey had two key purposes: a)
identifying countries which are the most significant sources of
profit-driven cybercrime; b) in each of these locations, determining the
level of impact of cybercrime. The ``source'' of cybercrime was defined
according to primary location rather than nationality. To ensure
consistency within the responses, only countries with United Nations
recognition were included as possible choices. The instructions also
clarified for participants that non-financially motivated threats, such
as state actors or cyber-bullying, were outside the scope of the survey.

The survey was structured around five major categories of cybercrime:

\begin{enumerate}
\def\labelenumi{\arabic{enumi}.}
\item
  \textbf{Technical products/services} (e.g.~malware coding, botnet
  access, access to compromised systems, tool production).
\item
  \textbf{Attacks and extortion} (e.g.~DDoS attacks, ransomware).
\item
  \textbf{Data/identity theft} (e.g.~hacking, phishing, account
  compromises, credit card comprises).
\item
  \textbf{Scams} (e.g.~advance fee fraud, business email compromise,
  online auction fraud).
\item
  \textbf{Cashing out/money laundering} (e.g.~credit card fraud, money
  mules, illicit virtual currency platforms).
\end{enumerate}

Participants were asked to nominate up to five countries they considered
to be the ``most significant sources'' of each cybercrime category. They
then rated each of these countries in response to three questions: ``How
impactful is the cybercrime, from 1-10?''; ``How professional are the
cybercrime offenders, from 1-10?''; and ``How technically skilled are
the cybercrime offenders, from 1-10?''.

\subsection{Data analysis}\label{data-analysis}

Drawing on the survey responses, rankings and scores were generated both
for each category (``type'') of cybercrime (e.g.~Technical
products/services or Scams) and for a combined overall WCI metric for
each nominated country across all the cybercrime categories
(``overall''). For a given category of cybercrime, a country's
WCI\textsubscript{type} score was calculated first by averaging the
average scores of the three measures of impact, professionalism and
technical skill for all nominations for that country:

\[
\mathrm{Country\ Score}_{\mathrm{type}} = \frac{1}{N} \sum_{i=1}^{N} \frac{I_i + P_i + TS_i}{3}
\]

Then, to prevent artificially high rankings based on a small number of
nominations, this country score was multiplied by the proportion of
experts who nominated this country. It's then multiplied by ten, thereby
producing a score out of 100:

\[
\mathrm{WCI}_{\mathrm{type}} = \mathrm{Country\ Score}_{\mathrm{type}} \ast \left( \frac{\mathrm{nominations}}{92} \right) \ast 10
\] Each country's WCIoverall score was calculated by taking the Country
Scoretype for each of the five cybercrime types. We then averaged these
five type scores. We multiplied this average by the total nominations
across all cybercrime types, divided by the total number of possible
nominations for each country. To reach a score out of 100, we then
multiplied this by ten:

\[
\mathrm{WCI}_{\mathrm{overall}} = \left( \frac{1}{5} \right) * \sum_{i=1}^{\mathrm{type}} * \left( \frac{\sum_{i=1}^{\mathrm{type}} \mathrm{nominations}}{460} \right) * 10
\]

\subsection{Biases and robustness}\label{biases-and-robustness}

We took a number of steps to increase the validity and reliability of
this survey. First, to protect data quality, we included prior warnings
about realistic time expectations so that only those with sufficient
time to complete the survey properly were included in the sample. We
also incorporated visual clues and attention checks throughout the
survey. For example, we provided a repeated image of a world map to
encourage participants to think broadly about possible countries they
would select, and perhaps beyond their instinctive choices. In order to
avoid survey fatigue (Backor et al. 2007; Crawford et al. 2001; Marcus
et al. 2007) we designed the survey to be as short as possible (taking
approximately 30 minutes to complete) and allowed it to be completed
within a 2-week window. These elements were intended both to select out
disinterested participants and encourage those that completed the survey
to do so seriously and thoughtfully.

\subsection{Changes for WCI 2023}\label{changes-for-wci-2023}

To enhance comparability, we intentionally kept as many aspects of the
survey instrument and approach as consistent as possible across the 2021
and 2023 waves. But, after reviewing the participant feedback comments
made as part of the WCI 2021 survey and then conducting an additional
focus group in early 2023 to probe whether/what changes should be made
going forward, we decided to make three minor refinements to the survey
instrument for WCI 2023. First, questions about participant area of
expertise were made mandatory instead of optional (but with a response
choice not to disclose in each case). Second, the order in which the
cybercrime type categories were presented to participants was
randomized. We made this change to reduce the risk/impact that
participants might `prime' themselves to nominate the same countries (or
rate them in the same way) as they progressed through the survey. Third,
while WCI 2021 was only available in English, for WCI 2023, the survey
was available not only in English, but also translated into Chinese,
Spanish, Russian, and French.

\subsection{Participant sample}\label{participant-sample}

Recruiting participants across both survey waves was a careful and
time-consuming process. Leading cybercrime experts are themselves a
hard-to-reach population. Bruce et al. (2024) outline the sampling
approach:

\begin{quote}
``The heart of our strategy involved purposive sampling. For an index
based entirely on expert opinion, ensuring the quality of these experts
(and thereby the quality of our survey results) was of the utmost
importance. We defined ``expertise'' as adult professionals who have
been engaged in cybercrime intelligence, investigation, and/or
attribution for a minimum of five years and had a reputation for
excellence amongst their peers. Only currently- or recently-practicing
intelligence officers and investigators were included in the participant
pool. While participants could be from either the public or private
sectors, we explicitly excluded professionals working in the field of
cybercrime research who are not actively involved in tracking offenders,
which includes writers and academics. In short, only experts with
first-hand knowledge of cybercriminals are included in our sample''
(p.~4).
\end{quote}

We used two strategies to approach participants. One was to identify
potential participants that matched our criteria through extensive
searches of public and semi-public sources (e.g.~LinkedIn, sites, media
articles, conference programs) and to ``cold'' contact them.
Additionally, we employed the ``snowball'' method, whereby the research
team used existing contacts with known cybercrime experts to gain
recommendations for and referrals to other experts (Christopoulos 2009;
Erickson 1979; Goodman 1961). All these experts also had to meet the
study's inclusion criteria, described above. To ensure we reached
diverse pockets of expertise, we made use of multiple, often unrelated,
``gatekeepers''. All these choices were intended to reduce bias, ensure
the inclusion of appropriate experts, and to increase the number of
experts from different regions.

The WCI is not formally intended to be a panel survey. There are several
reasons for this (see (Bruce et al. 2024) for a discussion), but the
most important is that individuals from an earlier wave may cease to be
experts matching the inclusion criteria for the next wave. For instance,
they may have retired or changed roles so that they no longer have
direct coverage of cybercrime operations. Conversely, new experts will
emerge who have either begun careers or switched to new roles, which
over time allow them to meet the inclusion criteria. With that said,
when conducting WCI 2023, for consistency, we sought to include as many
participants as possible from the initial WCI 2021 survey wave. The
sample size of 91 in 2023 is almost identical to the 92 participants in
2021. But only 73 participants from WCI 2021 returned for WCI 2023.
There are several explanations for this drop, which might include the
reasons mentioned above, along with participation fatigue or being too
busy at that particular point in time.

Despite some changes in the sample, the overall distribution remained
similar. We contacted 232 individuals to take part in the survey, of
which 123 agreed and were sent link to participate. Out of these 123, a
total of 91 people completed the survey, giving us an overall response
rate of 39\%. As in 2021, the survey collected information on the
participants' primary nationality and their current country of
residence. One participant chose not to identify their nationality, a
decrease from four participants in 2021. Overall, participants
represented all five major geopolitical regions (Africa, the
Asia-Pacific, Europe, North America and South America), both in
nationality and residence. In line with the 2021 wave, the 2023
distribution was uneven and concentrated in particular
regions/countries. Table 1 captures the (minimal) change from WCI 2021
to WCI 2023, in terms of the regional backgrounds of experts. The choice
to provide translated versions of the survey appears to have had minimal
impact in increasing participants from particular regions. A full
breakdown of participants' nationality, residence, and areas of
expertise is included in the Supplementary Material.

\begin{table}
 \caption{Participant nationality WCI 2023 (compared to WCI 2021)}
  \centering
  \begin{tabular}{lll}
    \toprule
    Nationality (region)     & Total     & Percentage \\
    \midrule
Europe    & 37 (\textcolor{red!60!black}{-2})   & 41 (\textcolor{red!60!black}{-2\%}) \\
North America    & 29 (\textcolor{green!60!black}{+2})   & 32 (\textcolor{green!60!black}{+3\%}) \\
Asia Pacific    & 12 (\textcolor{green!60!black}{+2}) & 13 (\textcolor{green!60!black}{+2\%})  \\
Africa & 6 (\textcolor{red!60!black}{-1}) & 7 (\textcolor{red!60!black}{-1\%}) \\
South America & 6 (\textcolor{green!60!black}{+3}) & 7 (\textcolor{green!60!black}{+3\%}) \\
Prefer not to say & 1 (\textcolor{red!60!black}{-5}) & 1 (\textcolor{red!60!black}{-5\%}) \\
    \bottomrule
  \end{tabular}
  \label{tab:table1}
\end{table}

\section{Key findings}\label{key-findings}

This section outlines the key findings from WCI 2023, with a focused
comparison between these results and those of WCI 2021. While some
changes are noted and analysed, perhaps the key takeaway from this study
is that many of the results are similar across the two waves. In this
line, there are three more specific points to note.

First, it was a consistent finding across both survey waves that there
were a relatively small number of countries holding high rankings, both
for the WCI overall metric and within subcategory rankings. The identity
of these countries was also strongly consistent across the two survey
waves. As per WCI 2021, in 2023, Russia topped every category except for
Scams, which was topped by Nigeria (retaining this position from 2021).
Russia, USA, and China all appear in the top 5 of each category, as was
the case in 2021. The top 10 countries in the WCI Overall index remained
the same for 2023 as they were for 2021 (albeit in a slightly different
order: see Table 2). In short, the comparison of results suggests that a
small number of countries can be regarded as key cybercrime hubs, and
these appear to hold steady. Scores for each cybercrime type also
appeared to hold steady, despite some substantial score changes for
individual countries. To ensure that these results indicate a true
stability across the waves, we examined the average changes between each
wave and tested for significance. We found no evidence of systematic
change at the index level.

\begin{table}[ht]
 \caption{Top 20 WCI 2023 Overall rankings (compared to WCI 2021)}
  \centering
  \small
  \setlength{\tabcolsep}{4pt}
  \resizebox{\textwidth}{!}{%
  \begin{tabular}{lllccccc}
    \toprule
    Rank & Noms & Country & Impact & Professionalism & Technical skill & Average & WCI Score \\
    \midrule
1    & 329 (\textcolor{green!60!black}{+25})   & Russia & 8.82 (\textcolor{red!60!black}{-0.15}) & 8.47 (\textcolor{red!60!black}{-0.34}) & 8.60 (\textcolor{red!60!black}{-0.13}) & 8.63 (\textcolor{red!60!black}{-0.21}) & 62.40 (\textcolor{green!60!black}{+4.01})\\

2 (\textcolor{green!60!black}{+1})    &  170 (\textcolor{green!60!black}{+8})   & China & 8.31 (\textcolor{green!60!black}{+0.09}) & 7.81 (\textcolor{green!60!black}{+0.10}) & 7.96 (\textcolor{green!60!black}{+0.15}) & 8.03 (\textcolor{green!60!black}{+0.11}) & 29.99 (\textcolor{green!60!black}{+2.12})\\

3 (\textcolor{green!60!black}{+1})   &  152 (\textcolor{red!60!black}{-2})   & USA & 8.19 (\textcolor{green!60!black}{+0.20}) & 7.18 (\textcolor{red!60!black}{-0.03}) & 7.30 (\textcolor{green!60!black}{+0.08}) & 7.55 (\textcolor{green!60!black}{+0.09}) & 25.24 (\textcolor{green!60!black}{+0.23})\\

4 (\textcolor{red!60!black}{-2})   &  137 (\textcolor{red!60!black}{-65})   & Ukraine & 8.10 (\textcolor{red!60!black}{-0.26}) & 8.20 (\textcolor{red!60!black}{-0.09}) & 8.35 (\textcolor{green!60!black}{+0.11}) & 8.22 (\textcolor{red!60!black}{-0.08}) & 24.74 (\textcolor{red!60!black}{-11.70})\\

5    &  141 (\textcolor{red!60!black}{-2})   & Nigeria & 7.96 (\textcolor{red!60!black}{-0.29}) & 6.23 (\textcolor{red!60!black}{-0.26}) & 5.35 (\textcolor{red!60!black}{-0.44}) & 6.52 (\textcolor{red!60!black}{-0.33}) & 20.19 (\textcolor{red!60!black}{-1.09})\\

6    &  84 (\textcolor{red!60!black}{-12})   & Romania & 7.39 (\textcolor{green!60!black}{+0.27}) & 7.04 (\textcolor{red!60!black}{-0.01}) & 7.17 (\textcolor{green!60!black}{+0.02}) & 7.20 (\textcolor{green!60!black}{+0.09}) & 13.29 (\textcolor{red!60!black}{-1.54})\\

7    &  67 (\textcolor{green!60!black}{+2})   & North Korea & 8.01 (\textcolor{green!60!black}{+0.11}) & 7.66 (\textcolor{green!60!black}{+0.43}) & 7.91 (\textcolor{green!60!black}{+0.53}) & 7.86 (\textcolor{green!60!black}{+0.35}) & 11.58 (\textcolor{green!60!black}{+0.97})\\

8 (\textcolor{green!60!black}{+2})   &  75 (\textcolor{green!60!black}{+35})   & India & 7.51 (\textcolor{red!60!black}{-0.39}) & 6.60 & 6.09 (\textcolor{red!60!black}{-0.56}) & 6.73 (\textcolor{red!60!black}{-0.32}) & 11.10 (\textcolor{green!60!black}{+4.97})\\

9 &  69 (\textcolor{green!60!black}{+6})   & Brazil & 7.13 (\textcolor{green!60!black}{+0.23}) & 6.33 (\textcolor{red!60!black}{-0.02}) & 6.88 (\textcolor{green!60!black}{+0.57}) & 6.78 (\textcolor{green!60!black}{+0.26}) & 10.29 (\textcolor{green!60!black}{+1.35})\\

10 (\textcolor{red!60!black}{-2})    &  51 (\textcolor{red!60!black}{-6})   & UK & 7.80 (\textcolor{red!60!black}{-0.06}) & 6.75 (\textcolor{red!60!black}{-0.47}) & 6.59 (\textcolor{red!60!black}{-0.17}) & 7.05 (\textcolor{red!60!black}{-0.23}) & 7.90 (\textcolor{red!60!black}{-1.12})\\

11    &  40 (\textcolor{green!60!black}{+7})   & Iran & 7.20 (\textcolor{green!60!black}{+0.32}) & 6.62 (\textcolor{green!60!black}{+0.17}) & 6.72 (\textcolor{green!60!black}{+0.09}) & 6.85 (\textcolor{green!60!black}{+0.19}) & 6.02 (\textcolor{green!60!black}{+1.25})\\

12    &  29 (\textcolor{green!60!black}{+4})   & Belarus & 7.45 (\textcolor{green!60!black}{+0.61}) & 7.66 (\textcolor{green!60!black}{+0.46}) & 7.76 (\textcolor{green!60!black}{+0.44}) & 7.62 (\textcolor{green!60!black}{+0.50}) & 4.86 (\textcolor{green!60!black}{+0.99})\\

13 (\textcolor{green!60!black}{+9})   &  27 (\textcolor{green!60!black}{+15})   & Vietnam & 6.56 (\textcolor{red!60!black}{-0.53}) & 6.04 (\textcolor{green!60!black}{+0.12}) & 5.81 (\textcolor{green!60!black}{+0.48}) & 6.14 (\textcolor{green!60!black}{+0.02}) & 3.64 (\textcolor{green!60!black}{+2.05})\\

14 (\textcolor{green!60!black}{+2})   &  19 (\textcolor{green!60!black}{+5})   & Israel & 7.47 (\textcolor{red!60!black}{-0.95}) & 8.32 (\textcolor{green!60!black}{+0.10}) & 8.42 (\textcolor{green!60!black}{+0.35}) & 8.07 (\textcolor{red!60!black}{-0.17}) & 3.37 (\textcolor{green!60!black}{+0.86})\\

15 (\textcolor{green!60!black}{+14})   &  17 (\textcolor{green!60!black}{+9})   & Indonesia & 7.76 (\textcolor{green!60!black}{+0.89}) & 6.29 (\textcolor{red!60!black}{-0.58}) & 6.24 (\textcolor{red!60!black}{-0.14}) & 6.76 (\textcolor{green!60!black}{+0.06}) & 2.53 (\textcolor{green!60!black}{+1.36})\\

16 (\textcolor{green!60!black}{+2})   &  16 (\textcolor{green!60!black}{+3})   & Germany & 6.88 (\textcolor{red!60!black}{-1.12}) & 6.31 (\textcolor{red!60!black}{-1.23}) & 7.19 (\textcolor{red!60!black}{-0.35}) & 6.79 (\textcolor{red!60!black}{-0.90}) & 2.39 (\textcolor{green!60!black}{+0.21})\\

17 (\textcolor{green!60!black}{+11})   &  13 (\textcolor{green!60!black}{+3})   & Turkey & 7.77 (\textcolor{green!60!black}{+2.27}) & 7.15 (\textcolor{green!60!black}{+1.45}) & 6.77 (\textcolor{green!60!black}{+1.17}) & 7.23 (\textcolor{green!60!black}{+1.63}) & 2.07 (\textcolor{green!60!black}{+0.85})\\

18 (\textcolor{red!60!black}{-3})   &  12 (\textcolor{red!60!black}{-4})   & Moldova & 7.42 (\textcolor{green!60!black}{+0.04}) & 7.83 (\textcolor{green!60!black}{+0.65}) & 7.67 (\textcolor{green!60!black}{+0.10}) & 7.64 (\textcolor{green!60!black}{+0.26}) & 2.01 (\textcolor{red!60!black}{-0.55})\\

19 (\textcolor{red!60!black}{-5})   &  14 (\textcolor{red!60!black}{-6})   & South Africa & 7.14 (\textcolor{green!60!black}{+0.19}) & 6.07 (\textcolor{green!60!black}{+0.72}) & 5.86 (\textcolor{green!60!black}{+0.36}) & 6.36 (\textcolor{green!60!black}{+0.42}) & 1.96 (\textcolor{red!60!black}{-0.62})\\

19    &  12   & Netherlands & 7.58 (\textcolor{red!60!black}{-0.17}) & 7.67 (\textcolor{green!60!black}{+0.42}) & 7.00 (\textcolor{red!60!black}{-0.08}) & 7.42 (\textcolor{green!60!black}{+0.06}) & 1.96 (\textcolor{green!60!black}{+0.04})\\
    \bottomrule
  \end{tabular}%
  }
  \label{tab:table2}
\end{table}
\begin{figure}
  \centering
  \includegraphics[width=\textwidth]{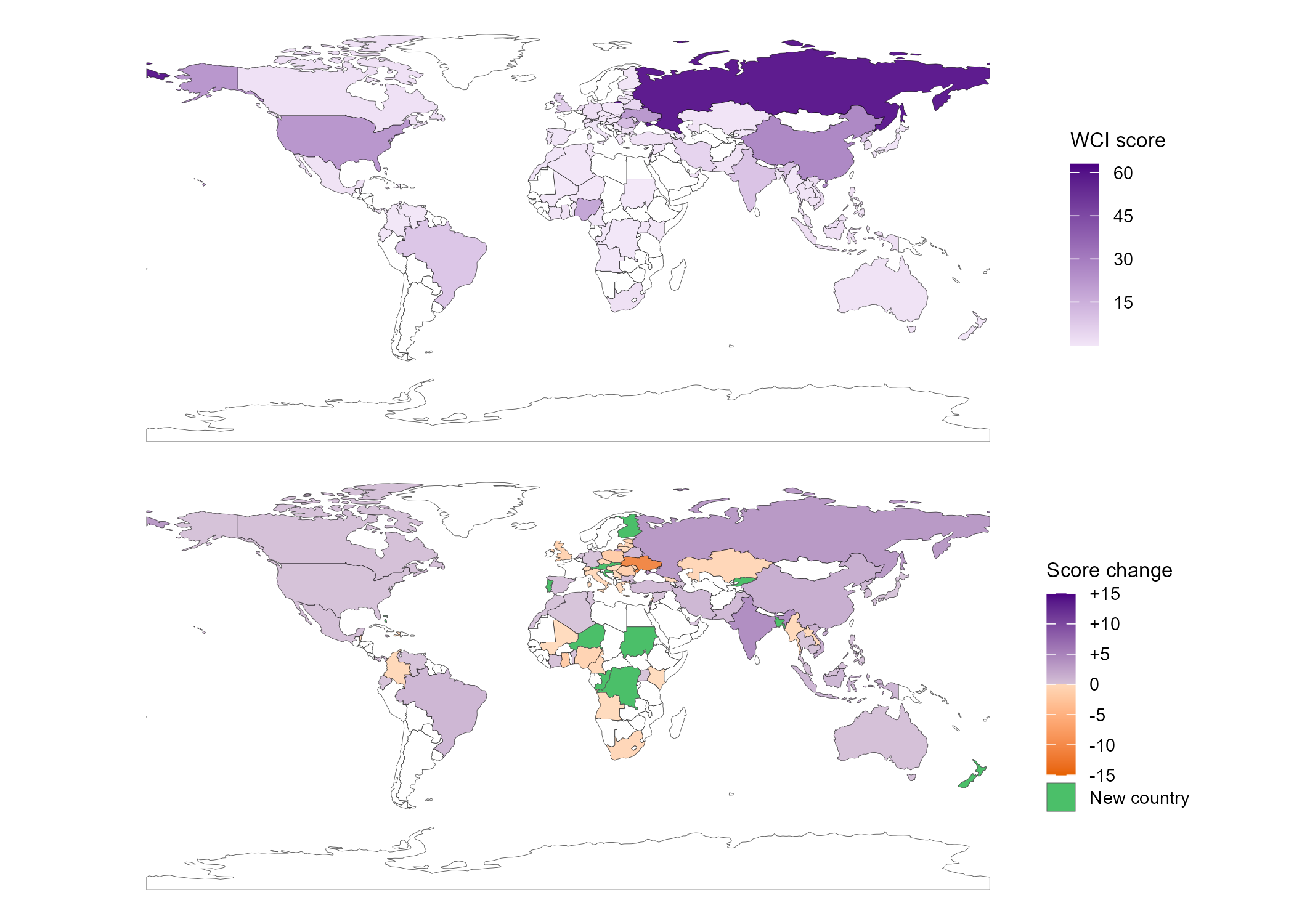}
  \caption{Chloropleth maps of WCI 2023 Score (top) and WCI Score changes from 2021-2023}
  \label{fig:fig1}
\end{figure}

Second, despite evidence for a small number of key hubs across both
survey waves, a relatively large number of countries were nominated
across both 2023 and 2021. In 2023, a total of 91 countries received
nominations, slightly under the 97 nominated countries in 2021. While
fewer countries were nominated in 2023, 19 of those countries were new
to the Index, and had not been nominated in 2021. This is a significant
change, representing a 20\% change in the composition of the Index. But
it is notable that all 19 new countries -- and also all the WCI 2021
countries that were no longer nominated in WCI 2023 -- appear relatively
low in the WCI rankings. None of the newly added or removed countries
appear higher than rank 34 in the Overall index, and the majority appear
in the bottom half of the rankings, which generally indicates less
significant cybercrime activity. In short, while there is strong support
for a limited number of key cybercrime hubs, there is also good support
for the view that a relatively large list of countries presents at least
a moderate threat. This longer list is relatively stable but is more
subject to change, as the barrier to entry for just being nominated is
much lower.

Third, taking note of the broad findings above, we note some more
granular country-specific changes, which we discuss in more detail in
the following section. India's Overall WCI Score has significantly
increased. In 2023, it appeared in a top 5 for the first time, ranking
3rd in the Scams category, up from 6th in 2021. Russia's Overall WCI
Score also increased by a similar margin. But perhaps the headline
finding is that Ukraine's scores have significantly decreased across all
types of cybercrime. This can be mostly attributed to a significant drop
in nominations, as its scores across the three measures of Impact,
Professionalism and Technical skill have all remained relatively stable
from WCI 2021 to WCI 2023. These results indicate that even if the
overall WCI results are quite stable over time, there may be changes for
a small number of specific countries, which are worthy of discussion
(see below). Fig. 1 visually summarises the key results of WCI 2023 and
changes when compared to WCI 2021.

\section{Discussion}\label{discussion}

By comparing the results from WCI 2023 with the 2021 iteration, there
appear to be relatively minor changes. Based on consistent findings
across the two waves, this paper suggests a hypothesis: that the global
geography of cybercrime does not change rapidly. Both the key cybercrime
hubs, and the longer list of moderate cybercrime producers, remained
largely consistent. This aligns with a broader body of research arguing
the cybercrime is more static and embedded than many believe (see
(Lusthaus 2024, 2013; Leukfeldt et al. 2017; Collier et al. 2021;
Collier and Hutchings 2023; Wall 2015) and for similar discussions of
organised crime see (Shelley 1995; Varese 2011)). Nonetheless, given
this is only one study and one form of data collection over a short span
of time, this remains only a supposition. Future research would need to
provide support (or challenge) to this hypothesis on the stability of
cybercrime geography, particular over longer periods.

Beyond this general hypothesis, we use this discussion section to
explore some nuances within the data, both comparing results between
2021 and 2023, as well as discussing some aspects that were not in the
scope of the original WCI paper (Bruce et al. 2024). The key subsections
here concern the noteworthy changes to a small number of countries;
discussion of regional findings; comparing the technical levels of
cybercrime hubs; an assessment of overall change between 2021 and 2023.

\subsection{Country changes}\label{country-changes}

As there were some indications of country-level change, it is also
useful to discuss some of the specific findings. As noted, India's
overall rank and WCI Score significantly increased, and did so across
all types of cybercrime except Technical Products and Services. It now
sits within the top 5 for Scams. This perhaps should not be a major
surprise. Over recent years, there has been increased reporting on
cybercrime originating from both India and China. The growth in Chinese
cybercrime likely began slightly earlier, including the phenomenon of
``Pig Butchering'' (Cross 2024; Luo 2024; Maras and Ives 2024; UNODC
2025; Wang and Zhou 2023) and was captured in WCI 2021. The rise of
Indian cybercrime, particularly involving scams, also has also been well
documented within the last couple of years (Bhat 2024; Biswas 2024;
Lemos 2025; Sutariya et al. 2025) and WCI 2023 appears to have captured
this rise.

In terms of explaining the fall in Ukraine's WCI scores/ranks -- and the
rise in Russia's scores -- the ongoing war is likely a relevant factor.
WCI 2021 was collected prior to the Russian invasion in February 2022.
Data collection for WCI 2023 began over a year after the invasion began.
Taking measures before and after this event was purely by chance, but
offers us a natural experiment of sorts. While other factors may also be
relevant, it's plausible that the invasion explains Ukraine's lessening
significance as a cybercrime hotspot, as well as Russia's relative
growth. There are several possible explanations we could consider.
First, Ukraine's offenders may have been recruited for the war effort,
formally or informally, which diverted attention away from
profit-motivated offending (Karagiannopoulos 2023). Second, some may
have been killed, injured, recruited as soldiers, or been subject to
bombardment or other disruptions that limited their ability to engage in
cybercriminal operations (Rodeheffer 2025). Third, some may have fled
the country and have started working elsewhere. Certain offenders may
even have relocated to Russia, as it was known that Russian-speaking
cybercriminals had historically moved somewhat freely across borders in
the region (Lusthaus 2018). Indeed, some offenders may have been
non-Ukrainians operating within that country before the invasion. Tied
to this migration point, a small number of Ukrainian cybercriminals may
have been arrested after departing Ukraine to otherwise ``safer''
jurisdictions. This was the case with Mark Sokolovsky, developer of a
prolific malware-as-a-service scheme, whose flight from Ukraine enabled
his arrest in the Netherlands (US DOJ 2024). Finally, it is possible
that Ukraine's change in score may reflect a level of sympathy from the
survey respondents; likewise, a lack of sympathy for Russia might
explain that change in score. While we can consider these various
possible explanations, a more focused study on Ukrainian and Russian
cybercrime between 2021 and 2023 is required to address these questions
more directly.

\begin{table}
 \caption{China and India's WCI 2023 scores for each cybercrime type (compared to WCI 2021)}
  \centering
  \begin{tabular}{lcccccc}
    \toprule
    Country & Technical & Attacks & Data & Scams & Cash & Overall \\
    \midrule
China    & 40.08 (\textcolor{green!60!black}{+0.26})   & 30.95 (\textcolor{green!60!black}{+6.71}) & 32.16 (\textcolor{red!60!black}{-2.73}) & 19.34 (\textcolor{green!60!black}{+3.51}) & 27.00 (\textcolor{green!60!black}{+2.87}) & 29.99 (\textcolor{green!60!black}{+2.12}) \\
India    & 4.40 (\textcolor{red!60!black}{-0.06})   & 7.58 (\textcolor{green!60!black}{+3.96}) & 14.95 (\textcolor{green!60!black}{+8.13}) & 22.20 (\textcolor{green!60!black}{+9.44}) & 6.37 (\textcolor{green!60!black}{+3.37}) & 11.10 (\textcolor{green!60!black}{+4.97}) \\
    \bottomrule
  \end{tabular}
  \label{tab:table3}
\end{table}
\begin{table}
 \caption{Russia and Ukraine's WCI 2023 scores for each cybercrime type (compared to WCI 2021)}
  \centering
  \begin{tabular}{lcccccc}
    \toprule
    Country & Technical & Attacks & Data & Scams & Cash & Overall \\
    \midrule
Russia    & 79.34 (\textcolor{red!60!black}{-2.83})   & 80.15 (\textcolor{red!60!black}{-1.19}) & 73.00 (\textcolor{green!60!black}{+7.82}) & 33.15 (\textcolor{green!60!black}{+11.45}) & 46.37 (\textcolor{green!60!black}{+4.82}) & 62.30 (\textcolor{green!60!black}{+4.01}) \\
Ukraine    & 37.36 (\textcolor{red!60!black}{-15.61})   & 31.61 (\textcolor{red!60!black}{-19.15}) & 23.99 (\textcolor{red!60!black}{-12.02}) & 9.93 (\textcolor{red!60!black}{-1.27}) & 20.81 (\textcolor{red!60!black}{-10.46}) & 24.74 (\textcolor{red!60!black}{-11.70}) \\
    \bottomrule
  \end{tabular}
  \label{tab:table4}
\end{table}

\subsection{Regional changes}\label{regional-changes}

When we examine the overall results by region, two key outcomes are
apparent. First, the number of nominations European countries received
has decreased. But this can be largely explained by the significant drop
in number of nominations for Ukraine (-65 noms). Second, the Asia
Pacific region received the greatest increase in number of nominations
(+95), and increased in every measure of cybercriminality. These trends
are captured in Table 5.

\begin{table}[ht]
  \caption{Average WCI 2023 Overall scores by region (compared to WCI 2021)}
  \centering
  \small
  \setlength{\tabcolsep}{4pt}
  \resizebox{\textwidth}{!}{%
  \begin{tabular}{lllccccc}
    \toprule
    Region & Rank & Noms & Impact & Professionalism & Technical skill & Average & WCI score \\
    \midrule
Africa & 54 (\textcolor{green!60!black}{+5}) & 205 (\textcolor{red!60!black}{-14}) & 6.97 (\textcolor{red!60!black}{-0.55}) & 5.57 (\textcolor{green!60!black}{+0.25}) & 5.04 (\textcolor{red!60!black}{-0.26}) & 5.86 (\textcolor{red!60!black}{-0.15}) & 1.59 (\textcolor{red!60!black}{-0.21}) \\

Asia Pacific & 38 (\textcolor{green!60!black}{+4}) & 514 (\textcolor{green!60!black}{+95}) & 7.54 (\textcolor{green!60!black}{+0.32}) & 6.74 (\textcolor{green!60!black}{+0.05}) & 6.48 (\textcolor{green!60!black}{+0.60}) & 6.92 (\textcolor{green!60!black}{+0.32}) & 3.18 (\textcolor{green!60!black}{+0.83}) \\

Europe & 47 (\textcolor{red!60!black}{-4}) & 755 (\textcolor{red!60!black}{-76}) & 7.12 (\textcolor{red!60!black}{-0.27}) & 7.00 (\textcolor{red!60!black}{-0.13}) & 6.76 (\textcolor{red!60!black}{-0.19}) & 6.96 (\textcolor{red!60!black}{-0.20}) & 4.02 (\textcolor{red!60!black}{-0.47}) \\

North America & 52 (\textcolor{red!60!black}{-6}) & 186 (\textcolor{green!60!black}{+2}) & 7.99 (\textcolor{red!60!black}{-0.03}) & 7.07 (\textcolor{red!60!black}{-0.44}) & 7.13 (\textcolor{green!60!black}{+0.24}) & 7.40 (\textcolor{red!60!black}{-0.08}) & 3.06 (\textcolor{green!60!black}{+0.14}) \\

South America & 40 (\textcolor{green!60!black}{+2}) & 77 (\textcolor{green!60!black}{+3}) & 7.70 (\textcolor{green!60!black}{+1.17}) & 6.92 (\textcolor{green!60!black}{+1.26}) & 6.80 (\textcolor{green!60!black}{+1.66}) & 7.14 (\textcolor{green!60!black}{+1.36}) & 2.89 (\textcolor{green!60!black}{+0.32}) \\
    \bottomrule
  \end{tabular}%
  }
  \label{tab:table5}
\end{table}

These findings suggest the possible rise of Asia as a cybercrime power.
Part of this is likely to be driven by the above discussion of China and
India, which collectively represent a major proportion of the regional
and global population. That discussion was centred on the increasing
importance of scams in both countries, and the broader regional and
global expansion of those illicit enterprises. In isolating the results
related to just the Scam subcategory, we can see that that Asian
countries hold the highest average rank of 23rd (despite the region
containing a number of Pacific countries posing no serious cybercrime
threat). The number of nominations for scams in this region also
increased by 36.

It's worth examining a possible related factor in the increase in scams
in Asia Pacific. In recent years, there has been growing research and
media reporting on the rise of scam compounds -- often linked to the
exportation of Chinese cybercrime -- across Southeast Asia. While the
development of this phenomenon has a longer history, the industrialised
scam `factory' is relatively new and has been strongly associated with
Southeast Asia (Amerhauser and Goodwin 2026; Franceschini et al. 2023,
2025). The regional and global threats emanating from these compounds
has also grown. To look more closely at how the WCI may have captured
the rise in scam compounds, below are the detailed scores for five
countries known as housing the most significant compounds: Cambodia, the
Philippines, Laos, Thailand and Myanmar (Franceschini et al. 2025).

\begin{table}[ht]
  \caption{WCI 2023 scores for scam compound countries (compared to WCI 2021)}
  \centering
  \small
  \setlength{\tabcolsep}{4pt}
  \resizebox{\textwidth}{!}{%
  \begin{tabular}{lrrrrrrr}
    \toprule
     & \multicolumn{6}{c}{\textit{Scams} index} & \multicolumn{1}{c}{\textit{Overall} index} \\
    \cmidrule(lr){2-7} \cmidrule(lr){8-8}
    Country & Rank & Noms & Impact & Professionalism & Technical skill & WCI score & WCI score \\
    \midrule
Cambodia & 17 (\textcolor{green!60!black}{+22}) & 4 (\textcolor{green!60!black}{+3}) & 9.00 & 7.00 (\textcolor{red!60!black}{-2.00}) & 5.75 (\textcolor{green!60!black}{+4.75}) & 3.19 (\textcolor{green!60!black}{+2.50}) & 0.97 (\textcolor{green!60!black}{+0.55}) \\

Laos & 39 (\textcolor{red!60!black}{-5}) & 1 & 8.00 (\textcolor{red!60!black}{-2.00}) & 7.00 (\textcolor{red!60!black}{-3.00}) & 6.00 (\textcolor{green!60!black}{+4.00}) & 0.77 (\textcolor{red!60!black}{-0.03}) & 0.28 (\textcolor{red!60!black}{-0.21}) \\

Myanmar & 36 (\textcolor{green!60!black}{new}) & 1 (\textcolor{green!60!black}{new}) & 10.00 (\textcolor{green!60!black}{new}) & 6.00 (\textcolor{green!60!black}{new}) & 6.00 (\textcolor{green!60!black}{new}) & 0.81 (\textcolor{green!60!black}{new}) & 0.23 (\textcolor{red!60!black}{-0.28}) \\

Philippines & 16 & 5 (\textcolor{green!60!black}{+1}) & 8.00 (\textcolor{green!60!black}{+0.75}) & 6.20 (\textcolor{green!60!black}{+0.70}) & 4.40 (\textcolor{green!60!black}{+0.53}) & 3.41 (\textcolor{green!60!black}{+0.94}) & 1.35 (\textcolor{green!60!black}{+0.11}) \\

Thailand & 23 (\textcolor{green!60!black}{+21}) & 3 (\textcolor{green!60!black}{+3}) & 6.33 (\textcolor{red!60!black}{-1.67}) & 6.00 (\textcolor{red!60!black}{-1.00}) & 6.00 (\textcolor{green!60!black}{+5.00}) & 2.01 (\textcolor{green!60!black}{+0.43}) & 1.05 (\textcolor{green!60!black}{+0.05}) \\
    \bottomrule
  \end{tabular}%
  }
  \label{tab:scams_changes}
\end{table}

The WCI does appear to reflect some of the rise of scam compounds,
especially in: Cambodia's increased Scams score and rank; the
Philippines' increase in all cybercriminality measures; and Myanmar's
appearance in the Scams index for the first time. Within the Scams
index, the Philippines and Cambodia both appear in the top 20. With that
said, these Southeast Asian countries are not the very highest ranked
hubs, nor is their increase dramatic. The best likely explanation for
this is that any strong increase in Southeast Asian scam compounds and
their impact has occurred in the last 2-3 years. Only the earlier, less
pronounced development of these scams has been captured by the 2021 and
2023 WCI waves. It would be important to examine future waves for any
significant increases across these countries, and the scam category in
particular.

\subsection{Why so little change?}\label{why-so-little-change}

While there were some minor changes between 2021 and 2023, overall the
WCI results were remarkably similar. Here we reflect on why changes were
limited. The simplest answer is that 2 years is a small window for
change. This might seem obvious in hindsight, but this explanation still
carries meaning. In broad terms, this lack of change appears to support
the line of thinking that cybercrime is more stable and entrenched than
many believe (Lusthaus 2024, 2013; Leukfeldt et al. 2017; Collier et al.
2021; Collier and Hutchings 2023; Wall 2015). Much of the existing
literature in this line of work focuses on the stability of
cybercriminal business models and the ways in which offenders are
embedded in offline social networks/contexts. This study speaks to broad
aspects of business models (in terms of categories), but specifically
addresses cybercriminal geography and how this appears relatively stable
over this short time period. Of course, for other aspects of cybercrime,
such as shifts in malware code and anti-detection efforts, we may see
quite rapid and substantial changes within such a ``short'' time period
(Wall 2021).

One natural extension of viewing two years as ``too short a period''
would be to carry out additional WCI waves in the future to allow for a
longer period to examine the rates and nature of change (see below). A
related way of explaining the results and their value is to accept or
assume that two years is unlikely to see major geographical change, and
to view this study as a second measure that confirms the reliability of
the first. With waves in 2021 and 2023, if the measure is consistent, it
suggests reliability and robustness. If the data showed significant
change over this two-year period, this might be explained by real
empirical change, but it could also be explained by error, with the need
to identify flaws in the survey design or sampling of either wave, or
both. The results suggest neither substantial change nor error.

\section{Limitations and mitigations}\label{limitations-and-mitigations}

While the WCI was developed to offer some clear advantages for the
challenging task of measuring cybercriminal geography, this remains a
challenging task and the metric suffers from its own limitations. As our
approach remained similar to WCI 2021, the same limitations that were
noted in the original paper also apply to WCI 2023. Despite our efforts
to recruit a more diverse group of participants, and some successes in
reaching suitable experts from across the globe, most participants in
each survey wave were from Europe and North America. Offering translated
versions of the survey did not appear to overcome this challenge.
Equally, some issues around participant comprehension and the blurred
line between profit-driven cybercrime and other forms remain challenges
(for a deeper discussion of limitations and biases see (Bruce et al.
2024)).

There are some additional concerns that could be considered when making
the comparison between WCI 2021 and WCI 2023. A reasonable reader might
question whether respondents could be influenced by media and other
reporting within this time period and increase nominations/ratings for a
given country in response, intentionally or otherwise. For instance,
beyond their own direct experience and knowledge, published reports on
the rise on cybercrime in certain countries might encourage respondents
to nominate these countries and rank them highly. In the case of Russia
and Ukraine, nominations went up for the former and down for the latter,
which one might worry could have captured broader sentiments about the
war rather than a genuine change in actual cybercrime activity. While it
is important to bear this potential bias in mind when examining the 2023
results, this must be weighed against the rigor of the study and its
safeguards against `noise'. The carefully chosen sample is of leading
experts with direct knowledge of cybercrime, and the survey instrument
has been designed and refined to capture their direct knowledge of
cybercrime activity over what is reported by others.

Another reasonable concern might be around the rating behaviour of
participants, and whether any patterns emerged potentially threatening
validity. In 2023 we required participants to declare their areas of
expertise (although they could select ``N/A'' or ``Other''). We asked
them if they were an expert in one or multiple types of cybercrime (out
of the 5 types in the survey), and whether they were an expert in one or
multiple geographical regions (out of the 5 regions in the survey). It
is important to note that participants could nominate themselves as
experts in multiple types of crime and multiple regions, so there is
overlap in this rating behaviour. However, linear regression tests
concerning participant rating behaviour did not find strong evidence for
systematic rating behaviour. Where rating behaviour was statistically
significant (p\textless0.05) the explanatory power of the analysis, in
terms of adjusted r-squared scores, was extremely low or nil. For
example, on average, participants who identified as experts in
Data/identity theft rated countries in that cybercrime type 0.59 points
lower than non-experts (p \textless{} 0.05), but this trend only
accounted for approximately 2\% of the variation in the data (adj r2 =
0.02). All other areas of expertise yielded even lower significance,
with no area of expertise accounting for more than 1\% of the variation
in rating behaviour.

As well as testing for bias by area of expertise, we also tested for
bias by country of residence and nationality. We found no evidence of
statistically significant rating behaviour when participants nominated
the countr(ies) of their nationality. We did find statistically
significant evidence (p \textless{} 0.05) that, on average, participants
rated the country of their residence slightly higher, but this
difference was marginal (only 0.35 points higher) and explains less than
1\% of the variation in the data (adj r2 = 0.001). These results are
very similar to the 2021 survey, which also found a slight home-country
bias with effectively no explanatory value (+0.34 points ; adj r2 =
0.001). 48 participants (52\%) nominated either their country of
residence or nationality at some point during the survey. This is a
higher rate of home-nomination than in the 2021 survey (42 participants;
46\%). The majority of nominations (73\%) were for a country different
to the participant's own country of residence or nationality. This is a
lower proportion than in 2021 (83\%). It is difficult (if not
impossible) to determine exactly why this change is happening; it may
reflect a change in the breadth of expertise in our sample (e.g.~they
are becoming more focused on the crime in their own countries, rather
than the globe), or it may reflect something more banal (e.g.~our
experts are moving to countries of significant cybercriminal threat
because that's where the work is). This, however, is speculation. What
we can say with certainty is that while there is evidence that our
participants are nominating their own countries of residence more often,
there continues to be effectively no systematic positive or negative
influence on the scores these countries receive. All rating behaviour
tests can be found in the Supplementary Material.

Regarding bias, it is important to distinguish the methodological issues
faced by the WCI from the issues faced by indices investigating other
topics. For instance, Transparency International's Corruption
Perceptions Index (CPI) collects data from a dozen reputable
institutions who employ both country experts and business people, often
in conjunction with local residents who contribute both quantitative and
qualitative insights into their area. These corruption data are
collated, standardised, and then weighted by country at least every 2
years to produce the index (Transparency International 2025). The CPI
has faced a variety of critiques, the most common being that it fails to
measure `actual' levels of corruption, and instead merely reproduces
existing Western biases about and against various countries (for a
deeper discussion see (Heywood and Rose 2014; Charron 2016)).

One could seek to critique the WCI in a similar way, but the approaches
are not the same. While the CPI engages participants at the national
level and measures perceptions of corruption in each location, the WCI
samples a global population of leading cybercrime professionals to
obtain their expert assessment of the global distribution of offenders.
Like all measures the WCI is imperfect and has its own weaknesses, but
there is a key difference between measuring corruption through local
perceptions and measuring cybercrime through expert assessment tied to
direct specialised investigation experience.

Leaving aside close comparisons to the CPI, the stronger critique of the
WCI would be how well this expert assessment captures cybercrime
reality. While the measure is not perfect, as discussed above, it has
been carefully chosen as it provides higher validity than known
alternatives. The WCI 2021 paper (Bruce et al. 2024) also discusses
these alternatives to expert surveys. The two main alternatives are
legal data or technical data. Studies that rely on data from documented
arrests are biased towards actual/successful arrests. This approach
might make sense if looking at single country or even region (see for
example (Wu et al. 2025)). But at the global level it would be difficult
to meaningfully compare arrest rates of cybercriminals, given the
differences in how countries collect and disseminate arrest data. The
resulting analysis would be heavily weighted towards countries that keep
more detailed and accessible records, as well as those countries that
prioritise cybercrime investigations/prosecutions.

Technical data has two main weaknesses. First, offenders actively hide
their digital trail through proxies and other protections. For example,
the Dearden and Bergeron (2026) study of remote desktop hacking seeks to
use technical honeypot data to establish offender location and
characterise how attackers from different regions employ different
attack techniques. But they report that 79.5\% of their data is unusable
due to the high likelihood of attackers using VPNs. While the paper's
insights are useful and outline a promising way forward for capturing
technical `traces' of cybercrime at scale, the fundamental problem of
reliably establishing offender location in spite of VPN use remains
unsolved.

Second, even if researchers could somehow overcome these obfuscation
efforts or the offenders did not use these protections, much technical
data speaks to the geography of attack infrastructure rather than
offender location. For example, the location of servers used for an
attack, are not necessarily the location of the attacker. Chen et al.
(2023) discuss the drivers of cybercrime -- as well as its geography --
using a dataset that collates public lists of blocked IP addresses
across the globe. The authors rely on IP addresses (and their origin
country) as a weakly matched proxy for the location of offenders:
``Although the FireHOL IP blocklist has the potential to measure global
cybercrime at a high spatial resolution, IP-based measures may not
accurately capture the true locations of cybercriminals, as they may
simply exploit places with better ICT infrastructure'' (p.8). This
challenge is present in the paper's findings. Chen and co-authors find
evidence of ``high-income regions hosting the majority of cybercrime IPs
and lower-middle-income regions hosting the least'' (p.5). For example,
they find that parts of Australia have a high number of blocked IPs, but
that there is a relative absence of cybercrime IPs in Africa. This
finding does match the kind of offender distribution found in the WCI,
nor with the long history of evidence demonstrating the prevalence of
cybercriminal infrastructure and activity in the African region (Lazarus
2027) and relative lack of evidence in Australia. It is more reasonable
to assume that high income regions are the most likely locations of
technical infrastructure rather than the offenders who exploit this
infrastructure. This is, in fact, one of the reasons a cybercriminal
infrastructure category was not included in the WCI survey instrument,
as we believed that valid technical measures of infrastructure were
already available, but that these could not be used to measure other
forms of cybercriminal activity.

\section{Future research}\label{future-research}

There are numerous avenues for future research in this area. Our
intention is to deploy the survey again, next time with a gap greater
than two years. Ideally gaining data points from across at least a full
decade would provide a more accurate picture of key changes and trends
within global cybercrime geography. It would also speak directly to the
supposition that cybercrime geography changes slowly rather than
rapidly. Deploying survey waves over a longer period will allow for more
time to pass, and a higher likelihood of changes to cybercrime geography
in the intervening period. It will also allow a determination of whether
key events, such as the Ukraine war, have longer term impacts on
cybercriminal activity, or not.

While the length of the survey will continue to be a constraint to our
data collection -- our respondents are particularly time-poor -- we will
also consider adding a question at the end of the next survey wave
asking our participants to reflect on which countries and/or regions
that have changed most significantly since the last survey wave. This
will potentially allow us to calibrate the difference between our
experts' perception of where the greatest changes are happening
globally, and what the aggregate scores tell us where the greatest
change has actually happened.

Another key area of future work would be to focus study on specific
countries. There are a number of ways this could be done. First, using
the WCI as the baseline metric, seeking explanations as to why
cybercrime flourishes in some locations but not others is a natural
point of follow up. For instance, it might be studied whether countries
with high levels of corruption, unemployment, or poverty are more likely
to harbour significant cybercriminal activity than countries without
these characteristics. Second, research could focus on case studies of
countries and examine both the local explanations for cybercrime
emergence, as well as the internal geography of offenders in these
locations. The latter could be carried out through expert survey but, as
noted above, the use of legal records may become a more appropriate
source of data when direct cross country comparisons are not being made.
Third, matched case studies (Mill 2006; Tarrow 2010) could also allow
comparisons that shed light on possible explanations of why some
countries become cybercrime hubs and others do not. These comparisons
could be of countries with similar profiles but different outcomes (only
one case is a cybercrime hub). Alternatively, countries could be chosen
that are very different but have the same outcome (both are cybercrime
hubs). Finally, research could also examine possible transnational
components of cybercrime geography. Some relevant questions might
include: Are countries that share a physical border more likely to have
similar cybercriminality profiles? Do shared language/culture or formal
migration agreements/pathways increase the chance that cybercrime
spreads and a new hub might emerge? Are there cases where cybercrime
offenders have or have not successfully migrated to new locations?

\section{Conclusion}\label{conclusion}

By comparing the latest results of WCI 2023 to the earlier wave of WCI
2021, we see limited change. As such, this paper suggests that
cybercrime geography does not undergo significant changes within small
periods of time. The global map of cybercrime hubs remained largely the
same between 2021-2023, and only few of the top 10 countries
meaningfully changed their scores. There was a little movement in the
long tail, with some lower scoring countries no longer receiving
nominations as major sources of cybercrime, and others being nominated
for the first time. But, overall, the WCI has remained relatively
stable. This suggests that the conditions necessary for cybercrime to
flourish likely remain at least somewhat steady over the short to medium
term. But given there are only two survey waves included in this study,
and they span only a two-year period, additional research is required to
formally test the supposition that cybercrime geography does not change
rapidly.

Improving the measurement of global cybercrime is an important policy
concern as it allows both the public and private sectors to focus their
attention and resources on those locations that present the most serious
threats. If cybercriminal geography is relatively stable this is good
news for policymakers as it allows them to develop longer-term plans,
rather than having to adapt rapidly to a changing environment which
could threaten the development and implementation of interventions. But
it is also important to update this data at various points to keep
abreast of any significant changes when they do occur. This may allow
policymakers to identify emerging cybercrime hubs and seek to implement
earlier interventions. While this remains one of the initial papers in
this research agenda, in conjunction with our first paper, it lays some
important foundations for a valuable line of research going forward.

\section{Funding}\label{funding}

This project has received funding from the European Research Council
(ERC) under the European Union's Horizon 2020 research and innovation
program (Grant agreement No.~101020598 -- CRIMGOV, Federico Varese PI).
FV received the award and is the Primary Investigator. The ERC did not
play any role in the study design, data collection and analysis,
decision to publish, or preparation of the manuscript. Funder website:
\url{https://erc.europa.eu/faq-programme/h2020}.

\section{Acknowledgements}\label{acknowledgements}

The data collection for WCI 2021 was carried out as part of a
partnership between the Department of Sociology, University of Oxford
and UNSW Canberra Cyber. The data collection for WCI 2023, analysis, and
writing phases received support from CRIMGOV. Fig 1 was generated using
information from OpenStreetMap and OpenStreetMap Foundation, which is
made available under the Open Database License.

\section{Data availability}\label{data-availability}

Data from WCI 2021 is available at \url{https://osf.io/5s72x/}. Data
from WCI 2023 will be made available upon final publication.

\section{Conflict of interest
statement}\label{conflict-of-interest-statement}

The authors declare no conflict of interest.

\newpage

\section*{References}\label{references}
\addcontentsline{toc}{section}{References}

\protect\phantomsection\label{refs}

\end{document}